\documentclass[a4paper,UKenglish,cleveref,autoref]{lipics-v2021}
\usepackage{bm}
\usepackage{tikz}
\usetikzlibrary{automata,positioning}

\nolinenumbers

\title{Shuffles of Data Words and Reachability of Data VASS}

\author{Yoav Danieli}{Technion -- Israel Institute of Technology, Faculty of Computer Science, Haifa, Israel}{}{}{}
\authorrunning{Y. Danieli}
\Copyright{Yoav Danieli}


\hideLIPIcs

\newcommand{\Atoms}{\text{\normalfont\scshape Atoms}}
\newcommand{\N}{\mathbb N}
\newcommand{\Z}{\mathbb Z}
\newcommand{\A}{\bm A}
\newcommand{\M}{\bm M}
\newcommand{\rs}{\bm r}
\newcommand{\sig}{\bm\sigma}
\newcommand{\gam}{\bm\gamma}
\newcommand{\thet}{\bm\theta}

\newcommand{\letter}[2]{\langle #1,#2\rangle}
\newcommand{\add}[2]{{+}_{#1}(#2)}
\newcommand{\rem}[2]{{-}_{#1}(#2)}
\newcommand{\sh}{\mathrm{sh}}
\newcommand{\dom}{\operatorname{dom}}
\newcommand{\zerovec}{\bm 0}
\newcommand{\Bz}{B_0}
\newcommand{\Bo}{B_1}
\newcommand{\SUP}{L_{\mathrm{sup}}}
\newcommand{\LM}{L_{\M,\eta}}
\newcommand{\Kstar}{K_P^{\sh *}}
\newcommand{\go}[1]{\xrightarrow{#1}}
\newcommand{\cstep}{\longrightarrow}
\newcommand{\inc}{\mathsf{inc}}
\newcommand{\dec}{\mathsf{dec}}

\begin{document}

\maketitle

\begin{abstract}
A shuffle of data words interleaves words over an infinite alphabet,
whose letters carry atoms that can only be compared for equality. We
study the iterated shuffle of matched pairs, in which every letter that
adds an atom to a place is matched with a later letter that removes it,
and we relate it to register automata.
An accepted word of this shuffle
language is exactly a run of a data VASS between two empty
configurations. We prove that it is undecidable whether the shuffle
language intersects the language of a deterministic three-register
automaton that does not guess. Consequently, reachability in data VASS
over equality atoms is undecidable, which resolves a long-standing open
problem.
\end{abstract}

\section{Introduction}
\label{sec:intro}

A \emph{data word} is a finite word over an infinite alphabet whose
letters pair a label from a finite set with an \emph{atom}, such as an
identifier or a process name. \emph{Finite-memory automata}, introduced
by Kaminski and Francez~\cite{KaminskiF94} and also known as
\emph{register automata}, read data words with a fixed number of
registers that store atoms and compare them with the input for equality,
and the languages that they accept are called \emph{quasi-regular}. A
natural operation on such languages is the \emph{shuffle}, which
interleaves words and is the standard language-theoretic account of
concurrency, so that the \emph{iterated shuffle} of a language of short
sessions describes unboundedly many sessions that run side by side.

Over finite alphabets, shuffles are the language-theoretic face of Petri
nets. Gischer~\cite{Gischer81} related shuffle languages to Petri nets,
and the emptiness of the intersection of a regular language with the
iterated shuffle of a finite set of words is a reformulation of the
\emph{reachability problem} for \emph{vector addition systems with
states} (VASS), in which a finite-state controller adds \emph{tokens} to
\emph{places} and removes them. This problem is central to the
verification of concurrent systems, it was shown to be decidable by
Kosaraju~\cite{Kosaraju82} and Mayr~\cite{Mayr84}, and its complexity
was later determined to be
Ackermannian~\cite{LerouxS19,CzerwinskiO21,Leroux21}.

When tokens carry atoms, one obtains \emph{data VASS}, which are
equivalent to Petri nets with equality
data~\cite{LazicNORW08,RosaVelardoF11}. Coverability remains decidable
in this model, while reachability becomes undecidable as soon as atoms
are ordered~\cite{LazicNORW08} or transitions can create globally fresh
atoms~\cite{RosaVelardoF11}. For plain equality atoms, however,
reachability has remained a well-known open problem~\cite{Lasota16}.

Recent work has approached this problem from the decidable side, through
linear combinations of \emph{data vectors}~\cite{HofmanLT17},
bi-reachability~\cite{KaminskiL24} and integer
reachability~\cite{GuttenbergKL26}. When tokens are bare atoms, that is,
when the alphabet of tokens is simply the set of atoms and there are no
registers, one obtains the symmetric VASS of Kami\'nski and
Lasota~\cite{KaminskiL25}, for which reachability is decidable. The
obstacle to a lower bound is that the classical simulations of counter
machines need a zero test or an unbounded supply of fresh atoms, whereas
a transition of a data VASS inspects a bounded number of atoms and
cannot tell whether an atom has been seen before.

The tools for this problem come from the theory of languages over
infinite alphabets, where finite-memory automata~\cite{KaminskiF94} and
their relatives~\cite{NevenSV04} are by now understood as automata over
\emph{orbit-finite} sets~\cite{BojanczykKL14}. Commutative images of
quasi-regular languages were studied by Hofman et
al.~\cite{HofmanJLP21} and by Danieli~\cite{Danieli26}, and shuffle languages refine that study, since
membership in an iterated shuffle constrains every prefix of a word.
Data words were linked to Petri nets through two-variable
logic~\cite{BojanczykDMSS11} and to shuffle expressions through words
with nested data~\cite{BjorklundB07}, and on the side of computability
we rely on the \emph{two-counter machines} of Minsky~\cite{Minsky67}.

Our main result, Theorem~\ref{thm:reach}, is that reachability in data
VASS is undecidable, already for three places, three registers and
\emph{configurations} with the zero data vector. It follows from
Theorem~\ref{thm:shuffle}, which concerns the language $K_P$ of
\emph{matched pairs} $\add{p}{a}\,\rem{p}{a}$, where the two letters add
a token with atom $a$ to a place $p$ and remove it again. For three
places, it is undecidable whether the iterated shuffle of $K_P$
intersects the language of a given \emph{deterministic} finite-memory
automaton with three registers that does not \emph{guess}.

A finite-memory automaton compares a bounded number of atoms at any
moment, and nevertheless membership in the shuffle language can force
every new atom of a word to be compared with all earlier ones. This
yields a supply of pairwise distinct atoms, which simulate the zero
tests of a two-counter machine. The proof relies on the fact that a
token cannot be removed before it has been added, and it breaks down in
the integer semantics, where data vectors may take negative values and
reachability is decidable~\cite{GuttenbergKL26}, because a removal can
then leave a debt that is repaid later.

\textbf{Organization.} Section~\ref{sec:pre} fixes the notation, and
Section~\ref{sec:results} states the two theorems and derives the second
from the first. Section~\ref{sec:supply} constructs the language that
supplies distinct atoms, and Section~\ref{sec:machine} uses it to
simulate two-counter machines, which proves undecidability.

\section{Preliminaries}
\label{sec:pre}

Fix an infinite set
$\Atoms$ of atoms, which are denoted by $a,b,c$, possibly indexed or
primed
and $\Atoms^r_{\ne}$ for the set of $r$-tuples of pairwise distinct
atoms. Permutations of $\Atoms$ act on tuples, letters and words by
renaming atoms and a set that is closed under this action is
orbit-finite if it is a finite union of
orbits~\cite{BojanczykKL14}.

\subsection{Data words and their shuffles}

A data word is a word $\sig=\sigma_1\cdots\sigma_n$ over an infinite
alphabet, a set of data words is a \emph{data language}, and a
\emph{prefix} of $\sig$ is a word $\gam$ such that $\sig=\gam\thet$ for
some word $\thet$. A data vector over an alphabet $\Gamma$ is a function
$v\colon\Gamma\to\N$ whose domain $\dom(v)=\{\gamma\mid v(\gamma)>0\}$
is finite, its size $|v|$ is the sum of its values, and $\zerovec$
denotes the zero data vector. Data vectors are added and compared
pointwise, and we write a letter $\gamma$ also for the data vector that
is one at $\gamma$ and zero elsewhere, so that data vectors can be
written as formal sums such as $2\gamma+\gamma'$.

Throughout the paper, $P$ is a finite nonempty set of places. We
consider the labels $H=\{+_p,-_p\mid p\in P\}$ and the two alphabets
$\Sigma=H\times\Atoms$ and $\Gamma=P\times\Atoms$. The letters
$\letter{+_p}{a}$ and $\letter{-_p}{a}$ of $\Sigma$ are written $\add pa$
and $\rem pa$, and they are read as adding a token with atom $a$ to the
place $p$ and as removing such a token from it, where the elements
$\letter pa$ of $\Gamma$ are called tokens.

For a word $\sig\in\Sigma^*$, the data vectors $v^+_{\sig}$ and
$v^-_{\sig}$ over $\Gamma$ count, for every token $\letter pa$, the
occurrences of $\add pa$ and of $\rem pa$ in $\sig$. The word $\sig$ is
\emph{admissible} if $v^-_{\gam}\le v^+_{\gam}$ for every prefix $\gam$
of $\sig$, which means that no prefix removes a token more often than it
has added it. For an admissible word we put
$v_{\sig}=v^+_{\sig}-v^-_{\sig}$, and we write $v_{\sig}(p)$ for the data
vector $a\mapsto v_{\sig}(\letter pa)$ over $\Atoms$, which describes the
contents of the place $p$ after $\sig$.

An admissible word $\sig$ is called \emph{balanced} if it leaves all
places empty, that is, if $v_{\sig}=\zerovec$. A simple example of a
balanced word with two atoms at one place is
$\add pa\,\add pb\,\rem pa\,\rem pb$. In contrast, the word
$\add pa\,\rem pb\,\rem pa\,\add pb$ adds and removes every token
equally often, but it is not even admissible, because its second letter
removes a token that has not been added yet.

\begin{definition}\label{def:shuffle}
The iterated shuffle $L^{\sh *}$ of a data language $L$ consists of the
words whose positions can be partitioned into finitely many
subsequences, each of which spells a word of $L$ when read in increasing
order of positions, where the empty word arises from the empty
partition. 
\end{definition}

The language of matched pairs over $P$ is
$K_P=\{\add pa\,\rem pa\mid p\in P,\ a\in\Atoms\}$.
The iterated shuffle of matched pairs $\Kstar$ has a simple description, which we
use throughout instead of the definition.

\begin{lemma}\label{lem:balance}
A word $\sig\in\Sigma^*$ belongs to $\Kstar$ if and only if it is
balanced.
\end{lemma}
\begin{proof}
If the positions of $\sig$ are partitioned into matched pairs, then
every removal is paired with an earlier addition of the same token and
different removals are paired with different additions, so that every
prefix of $\sig$ is admissible and $v^+_{\sig}=v^-_{\sig}$. Conversely,
if $\sig$ is balanced, then we pair each letter $\rem pa$, from left to
right, with the earliest occurrence of $\add pa$ that is not yet paired,
which exists by admissibility, and no addition remains unpaired at the
end because $v^+_{\sig}=v^-_{\sig}$.
\end{proof}

\subsection{Finite-memory automata}

\begin{definition}\label{def:fma}
An $r$-register finite-memory automaton over $\Sigma=H\times\Atoms$ is a
tuple $\A=\langle S,s_0,F,H,\rs_0,\mu\rangle$, where $S$ is a finite set
of states, $s_0\in S$ is the initial state, $F\subseteq S$ is the set of
accepting states, $H$ is a finite set of labels,
$\rs_0\in\Atoms^r_{\ne}$ is the initial register assignment, and $\mu$
is a finite set of transition rules $s\go{h,\varphi}s'$. Here
$s,s'\in S$ and $h\in H$, and the guard $\varphi$ is a Boolean
combination of equalities between the variables $x_1,x_2,\ldots,x_r$ for the
old register contents, the variable $y$ for the input atom, and the
variables $x'_1,x'_2,\ldots,x'_r$ for the new register contents.
\end{definition}

A configuration $[s,\rs]$ of $\A$ consists of a state $s$ and a register
assignment $\rs\in\Atoms^r_{\ne}$. A rule $s\go{h,\varphi}s'$ induces
the transition $[s,\rs]\go{\letter hb}[s',\rs']$ whenever
$(\rs,b,\rs')\models\varphi$, and a \emph{run} on a word $\sig$ is a
sequence of transitions that starts at $[s_0,\rs_0]$ and whose letters
spell $\sig$. The language $L(\A)$ consists of the words that have a run
ending in a state of $F$, and languages of this form are called
quasi-regular~\cite{KaminskiF94}.

The automaton is deterministic if every configuration has at most one
successor on every letter. It does not guess if, in every transition,
each new register content is an old register content or the input atom.

\begin{figure}[ht]
\centering
\begin{tikzpicture}[shorten >=1pt,node distance=40mm,auto,semithick]
 \node[state,initial,initial text={}] (s0) {$s_0$};
 \node[state] (s1) [right=of s0] {$s_1$};
 \node[state,accepting] (s2) [right=of s1] {$s_2$};
 \path[->] (s0) edge node {$+_p,\ x'_1=y$} (s1)
           (s1) edge[bend left=20] node {$-_p,\ x'_1=x_1$} (s2)
           (s2) edge[bend left=20] node {$+_p,\ y\ne x_1\land x'_1=y$} (s1);
\end{tikzpicture}
\caption{A one-register finite-memory automaton over the place $p$,
with initial state $s_0$ and accepting state $s_2$.}
\label{fig:fma}
\end{figure}
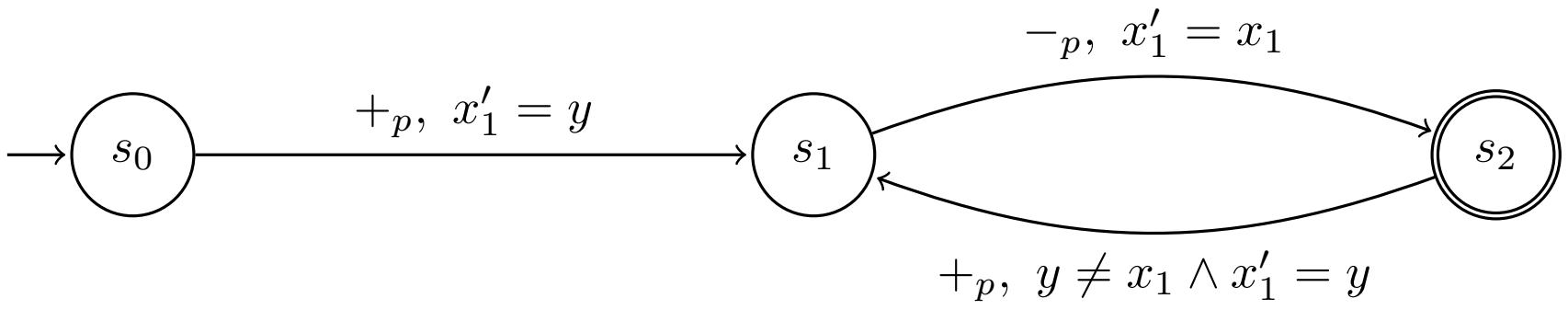

\begin{example}\label{ex:fma}
Figure~\ref{fig:fma} shows a one-register finite-memory automaton over
the single place $P=\{p\}$. Its first rule reads a letter $\add pa$ and
puts $a$ in the register, its second rule reads a letter $\rem pb$ with
an arbitrary atom and keeps the register, and its third rule reads a
letter $\add p{a'}$ whose atom differs from the register and replaces
the register by it. The automaton is deterministic and does not guess,
and it accepts the words
$\add p{a_1}\,\rem p{b_1}\cdots\add p{a_k}\,\rem p{b_k}$ with $k\ge1$
and $a_i\ne a_{i+1}$ for all $i<k$. Such a word is balanced exactly when
$b_i=a_i$ for every $i$, and membership in $\Kstar$ thus enforces a test
that the automaton does not perform.
\end{example}

\subsection{Data VASS}

We adopt the conventions of Guttenberg, Kami\'nski and Lasota~\cite{GuttenbergKL26}.

\begin{definition}\label{def:dvass}
A data vector addition system with states (data VASS) over $P$ with $r$
registers consists of a finite set of \emph{locations}, an orbit-finite
set $Q$ of \emph{states}, each of which is a pair of a location and a
register assignment in $\Atoms^r_{\ne}$, and an orbit-finite set $T$ of
\emph{transitions} $(q,u,q')$. Here $q,q'\in Q$, and the \emph{effect}
$u\colon\Gamma\to\Z$ is zero outside a finite set. 
\end{definition}

A configuration
$(q,v)$ consists of a state and a data vector over $\Gamma$, and there
is a \emph{step} $(q,v)\cstep(q',v+u)$ whenever $(q,u,q')\in T$ and
$v+u\ge\zerovec$.

The \emph{reachability problem} asks, for a data VASS and two of its
configurations, whether the second configuration can be obtained from
the first by a finite sequence of steps.

\begin{figure}[ht]
\centering
\begin{tikzpicture}[shorten >=1pt,node distance=40mm,auto,semithick,
  loc/.style={draw,rounded corners,minimum width=10mm,minimum height=7mm}]
 \node[loc] (l0) {$\ell_0$};
 \node[loc] (l1) [right=of l0] {$\ell_1$};
 \node[loc] (l2) [right=of l1] {$\ell_2$};
 \path[->] (l0) edge node {$+\letter{p}{x'}$} (l1)
           (l1) edge[bend left=20] node {$-\letter{p}{y},\ x'=x$} (l2)
           (l2) edge[bend left=20] node {$+\letter{p}{x'},\ x'\ne x$} (l1);
\end{tikzpicture}
\caption{A data VASS with one place, one register and three locations,
where $x$ and $x'$ denote the content of the register before and after
a step.}
\label{fig:dvass}
\end{figure}
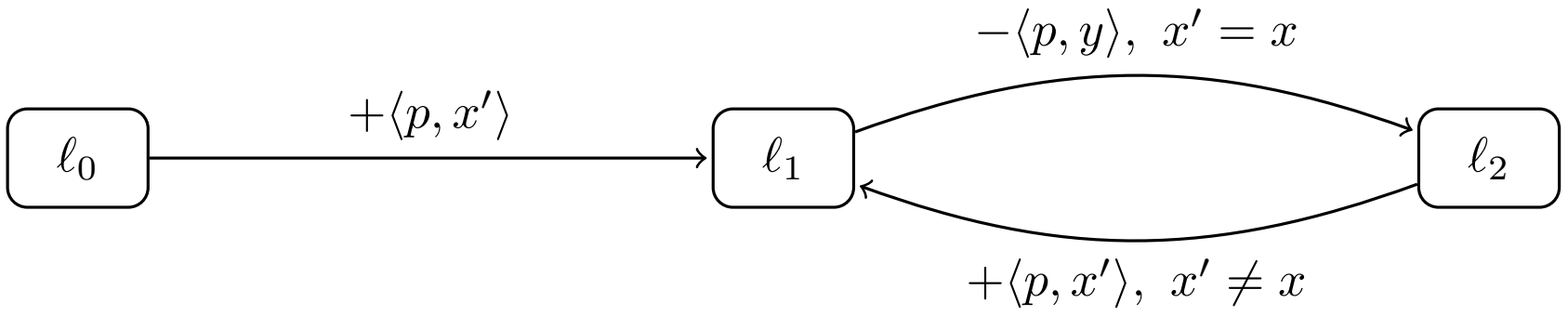

\begin{example}\label{ex:dvass}
Figure~\ref{fig:dvass} shows a data VASS over $P=\{p\}$ with one
register and three locations, which reads the letters of the automaton
in Figure~\ref{fig:fma} as effects. Its states are the pairs
$(\ell_i,a)$ of a location and an atom, and its transitions are
$((\ell_0,c),\letter pa,(\ell_1,a))$ and
$((\ell_1,a),-\letter pb,(\ell_2,a))$ for all atoms $a,b,c$, together
with $((\ell_2,a),\letter p{a'},(\ell_1,a'))$ for all atoms $a\ne a'$.

From the configuration $((\ell_1,a),\letter pa)$, the only possible step
removes the token $\letter pa$, because a step must not make the data
vector negative. The configuration $((\ell_2,a),\zerovec)$ is therefore
reachable from $((\ell_0,c),\zerovec)$, by the two steps that add and
remove the token $\letter pa$.
\end{example}

\section{Main results}
\label{sec:results}

Our two theorems concern three places, which we name $\Bz$, $\Bo$ and
$C$.

\begin{theorem}\label{thm:shuffle}
For $P=\{\Bz,\Bo,C\}$, it is undecidable whether
$L(\A)\cap\Kstar\ne\emptyset$ for a given deterministic three-register
finite-memory automaton $\A$ over $\Sigma$ that does not guess.
\end{theorem}

\begin{theorem}\label{thm:reach}
Reachability in data VASS is undecidable, even for systems with three
places and three registers and for configurations whose data vectors are
zero.
\end{theorem}

The proof strategy is as follows. We first derive
Theorem~\ref{thm:reach} from Theorem~\ref{thm:shuffle}, by reading the
letters of an automaton as the effects of transitions, as in
Example~\ref{ex:dvass}. We then prove Theorem~\ref{thm:shuffle} by
constructing a quasi-regular language that supplies distinct atoms in
Section~\ref{sec:supply} and by simulating two-counter machines with
these atoms in Section~\ref{sec:machine}.

\begin{proposition}\label{prop:toV}
Given an $r$-register finite-memory automaton $\A$ over $\Sigma$, one can
effectively construct a data VASS over $P$ with $r$ registers and two of
its states $q_0$ and $q_f$ such that $(q_f,\zerovec)$ is reachable from
$(q_0,\zerovec)$ if and only if $L(\A)\cap\Kstar\ne\emptyset$.
\end{proposition}
\begin{proof}
The states of the data VASS are the configurations of $\A$ together with
the pairs $[f,\rs]$ for a new location $f$ and all assignments
$\rs\in\Atoms^r_{\ne}$, and we put $q_0=[s_0,\rs_0]$ and
$q_f=[f,\rs_0]$. Every transition of $\A$ from $[s,\rs]$ to $[s',\rs']$
on a letter $\add pa$ or $\rem pa$ gives a transition between the same
states with effect $\letter pa$ or $-\letter pa$, and every
configuration $[s,\rs]$ with $s\in F$ has transitions of effect zero to
all states $[f,\rs']$. These sets are orbit-finite and computable,
because the guards of $\A$ are invariant under all permutations of
atoms.

By induction on the length of $\sig$, a run of $\A$ on $\sig$ is a
sequence of steps from the zero data vector if and only if $\sig$ is
admissible, and it then leads to the data vector $v_{\sig}$. Hence
$(q_f,\zerovec)$ is reachable from $(q_0,\zerovec)$ if and only if some
word of $L(\A)$ is balanced, and Lemma~\ref{lem:balance} completes the
proof.
\end{proof}

Theorem~\ref{thm:reach} follows from Theorem~\ref{thm:shuffle}, because
Proposition~\ref{prop:toV} turns the automata of that theorem into data
VASS with three places and three registers, and the two configurations of
the resulting instance of reachability have the zero data vector.

\section{A language that supplies distinct atoms}
\label{sec:supply}

In this section and the next we fix $P=\{\Bz,\Bo,C\}$, and we call $\Bz$
and $\Bo$ the \emph{bins} and $C$ the \emph{credit place}. We construct
a quasi-regular language $\SUP$ whose words list atoms $a_1,\ldots,a_n$
for an arbitrary even number $n\ge2$. We then show that an admissible
word of $\SUP$ that leaves the credit place empty lists pairwise
distinct atoms and ends with exactly one token for each of them in
$\Bz$.

\subsection{The language}

A word of $\SUP$ consists of $n$ \emph{rounds}. Round $i$ moves the
tokens of $a_1,\ldots,a_{i-1}$ one at a time from one bin, the
\emph{source}, to the other bin, the \emph{destination}. Each move
requires that the atom of the moved token differs from $a_i$, is paid
for with a \emph{credit} that carries $a_i$, that is, with a token of
the credit place, and earns a credit that carries $a_{i+1}$.

Formally, fix an even number $n\ge2$ and atoms $a_1,\ldots,a_n$ such
that $a_i\ne a_{i+1}$ for $1\le i<n$. For $2\le i\le n$, the source and
the destination of round $i$ are $U_i=B_{(i-1)\bmod 2}$ and
$V_i=B_{i\bmod 2}$, and the \emph{transfer} of an atom $b\ne a_i$ in
round $i$ is the word
\begin{equation}\label{eq:transfer}
 \thet_i(b)=
 \begin{cases}
 \rem{C}{a_i}\,\rem{U_i}{b}\,\add{V_i}{b}\,\add{C}{a_{i+1}} & \text{if } i<n,\\
 \rem{C}{a_i}\,\rem{U_i}{b}\,\add{V_i}{b} & \text{if } i=n .
 \end{cases}
\end{equation}

Let $\gam_i$ be a concatenation of transfers $\thet_i(b)$ for arbitrary
atoms $b\ne a_i$, where repetitions and the empty concatenation are
allowed. The rounds are the words
\begin{equation}\label{eq:rounds}
 \sig_1=\add{\Bo}{a_1}\,\add{C}{a_2},\quad
 \sig_i=\add{C}{a_{i+1}}\,\gam_i\,\add{V_i}{a_i}\ (2\le i<n),\quad
 \sig_n=\gam_n\,\add{V_n}{a_n},
\end{equation}
and $\SUP$ consists of all words $\sig_1\cdots\sig_n$ that are obtained
in this way. Note that the token of $a_i$ itself is added to the
destination by the last letter of round $i$, after all transfers.

\begin{example}\label{ex:honest}
Let $n=4$ and let $a_1,a_2,a_3,a_4$ be pairwise distinct. The word with
the rounds
\[
 \begin{aligned}
 \sig_1&=\add{\Bo}{a_1}\,\add{C}{a_2}, &
 \sig_3&=\add{C}{a_4}\,\thet_3(a_1)\,\thet_3(a_2)\,\add{\Bo}{a_3},\\
 \sig_2&=\add{C}{a_3}\,\thet_2(a_1)\,\add{\Bz}{a_2}, &
 \sig_4&=\thet_4(a_1)\,\thet_4(a_2)\,\thet_4(a_3)\,\add{\Bz}{a_4}
 \end{aligned}
\]
belongs to $\SUP$ and is admissible.

The contents of the three places after each round are shown in the
following table, in which every row is a round.
\[
 \begin{array}{c|lll}
 \text{round} & \Bz & \Bo & C\\ \hline
 1 & \zerovec & a_1 & a_2\\
 2 & a_1+a_2 & \zerovec & 2a_3\\
 3 & \zerovec & a_1+a_2+a_3 & 3a_4\\
 4 & a_1+a_2+a_3+a_4 & \zerovec & \zerovec
 \end{array}
\]

Every round spends all the credits that it finds, and the last round
earns none, so that the credit place is empty at the end.
\end{example}

\begin{example}\label{ex:cheat}
Consider instead the atoms $a,b,a,c$. After the first two rounds, which
proceed as in Example~\ref{ex:honest}, the bin $\Bz$ contains $a+b$ and
the credit place contains $2a$. In round 3 only the token of $b$ may be
moved, because $a_3=a$, and so the round spends only one of its two
credits. The other credit carries $a$ and can never be removed, since
the last round removes only credits that carry $c$.
\end{example}

The language $\SUP$ is quasi-regular, because an automaton needs to
remember only the atom of the current round, the atom of the next round
and the atom that is being moved.

\begin{lemma}\label{lem:parse}
The language $\SUP$ is accepted by a deterministic three-register
finite-memory automaton that does not guess and whose only accepting
state has no outgoing rules.
\end{lemma}
\begin{proof}
The automaton remembers at most three atoms at any time. Since registers
hold pairwise distinct atoms, an atom that is already in some register
is not written again, and the automaton records in its state which
register holds it. After the first round, in which it checks that $a_1$
and $a_2$ differ, the automaton remembers the atom $a_i$ of the current
round and keeps the parity of $i$, which determines $U_i$ and $V_i$, in
its state.

If a round begins with the label $+_C$, then the automaton checks that
the input atom differs from $a_i$ and remembers it as $a_{i+1}$, and
otherwise the round is the last one, which is allowed only for even $i$.
Within a round, a letter $\rem C{a_i}$ starts a transfer, during which
the automaton remembers the moved atom in order to check the remaining
letters, and a letter $\add{V_i}{a_i}$ ends the round. The automaton
then continues with $a_{i+1}$ in the role of $a_i$ or, after the last
round, enters its accepting state.
\end{proof}

\begin{lemma}\label{lem:prefix}
No proper prefix of a word of $\SUP$ belongs to $\SUP$.
\end{lemma}
\begin{proof}
The automaton of Lemma~\ref{lem:parse} is deterministic, and so a word
of $\SUP$ has exactly one run, which ends in the accepting state.
Since this state has no outgoing rules, the run cannot be continued, and
no proper extension of the word is accepted.
\end{proof}

\subsection{Emptying the credit place}

Fix an admissible word $\sig\in\SUP$ with its rounds~\eqref{eq:rounds}.
Let $m_i$ be the number of transfers in $\gam_i$, and let
$w_i=v_{\sig_1\cdots\sig_{i-1}}$ be the data vector at the beginning of
round $i$, where $w_{n+1}=v_{\sig}$. Recall that an atom also denotes a
data vector, so that $a_1+\cdots+a_k$ counts how often every atom occurs
in the list $a_1,\ldots,a_k$. We first record what the rounds do to the
three places, whatever transfers they contain.

\begin{lemma}\label{lem:entry}
For $2\le i\le n$, the two bins together contain
$w_i(\Bz)+w_i(\Bo)=a_1+\cdots+a_{i-1}$, the credit place contains
$|w_i(C)|=i-1$ tokens, and $\dom(w_i(C))\subseteq\{a_2,\ldots,a_i\}$.
\end{lemma}
\begin{proof}
The first round adds a token of $a_1$ to a bin and a credit that carries
$a_2$, which gives the three statements for $i=2$. Assume that they hold
for some $i<n$, and note that every transfer of round $i$ moves one token between the
bins and replaces a credit by a credit that carries $a_{i+1}$, so that
it preserves the sum of the two bin vectors and the size of the credit
vector. The two remaining letters of $\sig_i$ add one credit that
carries $a_{i+1}$ and one token that carries $a_i$ to a bin, which gives
the three statements for $i+1$.
\end{proof}

The number of transfers in a round is limited by the tokens that the
source can supply, and an atom that has occurred before lowers this
limit.

\begin{lemma}\label{lem:capacity}
For $2\le i\le n$, we have $m_i\le i-1-k_i$, where $k_i$ is the number
of indices $j<i$ with $a_j=a_i$.
\end{lemma}
\begin{proof}
Every transfer of round $i$ removes from $U_i$ a token whose atom
differs from $a_i$, and no letter of round $i$ adds a token to $U_i$. By
admissibility, $m_i$ is therefore at most the number of tokens in $U_i$
at the beginning of the round whose atom differs from $a_i$. By
Lemma~\ref{lem:entry}, the two bins together contain exactly one token
for each index $j<i$, and $k_i$ of these tokens carry $a_i$, which
leaves at most $i-1-k_i$ tokens for the transfers.
\end{proof}

Conversely, an empty credit place at the end forces many transfers, at
least in a round whose earlier atoms do not return in later rounds.

\begin{lemma}\label{lem:lower}
Suppose that $w_{n+1}(C)=\zerovec$, and let $2\le i\le n$ be such that
none of the atoms $a_{i+1},\ldots,a_n$ occurs among $a_1,\ldots,a_i$.
Then $m_i=i-1$.
\end{lemma}
\begin{proof}
Let $X=\{a_1,\ldots,a_i\}$, and consider the number of credits whose atom
belongs to $X$, which equals $i-1$ at the beginning of round $i$ by
Lemma~\ref{lem:entry}. Every transfer of round $i$ decreases this number
by one, because the transfer removes a credit that carries $a_i$, and
the credit that it adds, if any, carries $a_{i+1}$, which lies outside
$X$. All other letters of round $i$ and all letters of the later rounds
add or remove only credits whose atoms are among $a_{i+1},\ldots,a_n$,
and so they leave the number unchanged. Since no credit remains at the
end, we obtain $i-1-m_i=0$.
\end{proof}

The two bounds contradict each other at the last repetition of an atom,
which would have to be compared with all earlier atoms, including its
own earlier occurrence.

\begin{lemma}\label{lem:distinct}
If $w_{n+1}(C)=\zerovec$, then the atoms $a_1,\ldots,a_n$ are pairwise
distinct.
\end{lemma}
\begin{proof}
Suppose that some atom is repeated, and let $i$ be the largest index
such that $a_i=a_j$ for some $j<i$. If an atom $a_k$ with $k>i$ occurred
among $a_1,\ldots,a_i$, then $k$ would be a larger index with this
property, and so Lemma~\ref{lem:lower} applies to $i$ and gives
$m_i=i-1$. On the other hand, Lemma~\ref{lem:capacity} gives
$m_i\le i-2$, because $k_i\ge1$, which is a contradiction.
\end{proof}

Once the atoms are known to be distinct, every round must move all
tokens, and this determines the final contents of the bins.

\begin{proposition}\label{prop:supply}
If $w_{n+1}(C)=\zerovec$, then the atoms $a_1,\ldots,a_n$ are pairwise
distinct, $w_{n+1}(\Bz)=a_1+\cdots+a_n$ and $w_{n+1}(\Bo)=\zerovec$.
\end{proposition}
\begin{proof}
The atoms are pairwise distinct by Lemma~\ref{lem:distinct}, and so
Lemma~\ref{lem:lower} applies to every $i$ and gives $m_i=i-1$ for
$2\le i\le n$. The transfers of round $i$ thus remove $i-1$ tokens from
$U_i$, which by Lemma~\ref{lem:entry} are all the tokens in the two
bins, and they add them to $V_i$. After the last letter of round $i$,
the destination $V_i$ contains $a_1+\cdots+a_i$ and the source is empty.
The proposition follows by taking $i=n$, since $V_n=\Bz$ for even $n$.
\end{proof}

Finally, every list of pairwise distinct atoms is supplied by some word
of $\SUP$, which generalizes Example~\ref{ex:honest}.

\begin{lemma}\label{lem:realize}
For every even number $n\ge2$ and all pairwise distinct atoms
$a_1,\ldots,a_n$, there is an admissible word $\sig\in\SUP$ that lists
these atoms and satisfies $v_{\sig}(C)=\zerovec$.
\end{lemma}
\begin{proof}
Take $\gam_i=\thet_i(a_1)\cdots\thet_i(a_{i-1})$ for $2\le i\le n$. By
induction on $i$, at the beginning of round $i$ the source $U_i$
contains $a_1+\cdots+a_{i-1}$, the destination $V_i$ is empty and the
credit vector is $(i-1)a_i$. Indeed, all $i-1$ transfers of round $i$
can then be read, because each of them finds a credit that carries $a_i$
and a token in the source whose atom differs from $a_i$. After the
round, the bin $V_i=U_{i+1}$ contains $a_1+\cdots+a_i$, the bin $U_i$ is
empty, and the credit vector is $i\,a_{i+1}$ if $i<n$ and zero if $i=n$.
\end{proof}

\section{Simulating two-counter machines}
\label{sec:machine}

Two-counter machines are due to Minsky~\cite{Minsky67}, and we use them
in the formulation of Dudenhefner~\cite[Definition~2]{Dudenhefner22},
with counters indexed by 1 and 2. A machine $\M$ is a finite list of
instructions at the positions $0,1,2,\ldots$, each of which is $\inc_j$
or $\dec_j(q)$ for a counter $j$ and a position $q$. A configuration
$(p,c_1,c_2)$ of the machine consists of a position and the values of
the two counters.

At position $p$, the instruction $\inc_j$ adds one to $c_j$ and moves to
position $p+1$. The instruction $\dec_j(q)$ moves to position $p+1$ if
$c_j=0$, and otherwise it subtracts one from $c_j$ and moves to position
$q$. A configuration whose position lies outside the list is
\emph{halting}, and it is undecidable whether a given machine reaches a
halting configuration from a given configuration~\cite{Minsky67}, see
also~\cite[Theorem~6]{Dudenhefner22}.

\subsection{The simulating language}

Fix a machine $\M$ and a configuration $\eta=(p_0,d_1,d_2)$. We define a
language $\LM$ over $\Sigma$ in which the bin $\Bz$ serves as a
\emph{reserve} of unused atoms and the bin $\Bo$ as a \emph{work bin}.
Every counter $j$ has a \emph{current atom} $b_j$, and its value is
represented by the \emph{work count} of $b_j$, where the work count of
an atom $a$ after a prefix $\thet$ of an admissible word is
$v_{\thet}(\Bo)(a)$. A \emph{draw} for counter $j$ is a letter
$\rem{\Bz}{a}$, which removes an atom from the reserve and makes it the
current atom of the counter.

A word of $\LM$ begins with the \emph{loading segment}
\begin{equation}\label{eq:load}
 \rem{\Bz}{b_1}\,\rem{\Bz}{b_2}\,
 \bigl(\add{\Bo}{b_1}\bigr)^{d_1}\,\bigl(\add{\Bo}{b_2}\bigr)^{d_2},
\end{equation}
whose first two letters are draws for the two counters and whose
remaining letters fill the work bin according to $\eta$.

The word continues with one letter for every instruction that the
machine executes from position $p_0$, according to the following three
rows, of which the last one is a draw for counter $j$.
\begin{equation}\label{eq:instructions}
\begin{array}{l|l|l}
 \text{instruction at position } p & \text{letter} & \text{next position}\\ \hline
 \inc_j    & \add{\Bo}{b_j} & p+1\\
 \dec_j(q) & \rem{\Bo}{b_j} & q\\
 \dec_j(q) & \rem{\Bz}{a} & p+1
\end{array}
\end{equation}

An increment thus adds a token to the work bin, and a decrement removes
one. The \emph{zero branch} of a decrement, which is the third row,
abandons the current atom of the counter for an atom from the reserve,
and the tokens of the abandoned atom stay in the work bin for ever.

Once a halting position is reached, the rest of the word is a
\emph{cleanup}, which consists of letters $\rem{\Bz}{a}$ for arbitrary
atoms $a$ and of letters $\rem{\Bo}{b_1}$ and $\rem{\Bo}{b_2}$ for the
two current atoms. A word belongs to $\LM$ only if it reaches a halting
position, and we put $L=\SUP\,\LM$.

\begin{example}\label{ex:simulation}
Let $\M$ consist of the single instruction $\dec_1(0)$ at position 0,
and let $\eta=(0,2,0)$. The machine decrements the first counter twice,
returning to position 0 each time, and then finds the counter empty and
moves to the halting position 1.

After the word $\sig$ of Example~\ref{ex:honest}, the word $\gam\in\LM$ with the four segments
\[
 \rem{\Bz}{a_1}\,\rem{\Bz}{a_2}\,\add{\Bo}{a_1}\,\add{\Bo}{a_1},\qquad
 \rem{\Bo}{a_1}\,\rem{\Bo}{a_1},\qquad
 \rem{\Bz}{a_3},\qquad
 \rem{\Bz}{a_4}
\]
loads the configuration, performs the two decrements, takes the zero
branch by replacing $a_1$ with $a_3$, and cleans up the unused atom
$a_4$, so that $\sig\gam$ is balanced.

If the zero branch were taken after the first decrement already, then
one token of $a_1$ would stay in the work bin for ever, and the word
could not be balanced.
\end{example}

\begin{lemma}\label{lem:automaton}
From $\M$ and $\eta$ one can effectively construct a deterministic
three-register finite-memory automaton that does not guess and accepts
the language $L$.
\end{lemma}
\begin{proof}
The automaton first behaves like the automaton of
Lemma~\ref{lem:parse}, and when the latter accepts it continues with
$\LM$, for which it remembers the two current atoms. It checks the
loading segment~\eqref{eq:load} with a chain of states, and it then has
one state for every position of $\M$ and one accepting state for all
halting positions, in which it reads the cleanup. The two rows
of~\eqref{eq:instructions} for a decrement carry different labels, so
that the automaton is deterministic.

By Lemma~\ref{lem:prefix}, the passage between the two parts happens at
the only possible place, and so the automaton accepts exactly the words
of $L$.
\end{proof}

\subsection{Correctness of the simulation}

Fix a balanced word $\sig\gam$ with $\sig\in\SUP$ and $\gam\in\LM$. No
letter of $\gam$ uses the place $C$, and so the admissible word $\sig$
satisfies $v_{\sig}(C)=\zerovec$. By Proposition~\ref{prop:supply}, the
word $\gam$ starts with a reserve in which every atom occurs at most
once and with an empty work bin. The first lemma says that a draw
behaves like the creation of a fresh atom.

\begin{lemma}\label{lem:draw}
Every draw in $\gam$ takes an atom that no earlier draw has taken and
whose work count is zero. Moreover, the work count of an atom does not
change after the atom has been replaced as a current atom.
\end{lemma}
\begin{proof}
No letter of $\gam$ adds a token to $\Bz$, and so by admissibility every
atom is removed from $\Bz$ at most once in $\gam$, which shows that all
draws take different atoms. Every letter of $\gam$ at the place $\Bo$
carries the current atom of a counter. The work count of an atom is
therefore zero until a draw takes it, and it is constant after the atom
has been replaced.
\end{proof}

The second lemma says that a word cannot take the wrong branch of a
decrement, which is where balance is used.

\begin{lemma}\label{lem:branch}
At an instruction $\dec_j(q)$, the word $\gam$ takes the second row
of~\eqref{eq:instructions} only if the work count of $b_j$ is positive,
and the third row only if this work count is zero.
\end{lemma}
\begin{proof}
The second row removes a token that carries $b_j$ from $\Bo$, which by
admissibility requires a positive work count. The third row replaces
$b_j$, whose work count is constant from then on by
Lemma~\ref{lem:draw}. This work count is zero at the end of the word,
because $\sig\gam$ is balanced, and so it is zero when the third row is
taken.
\end{proof}

\begin{lemma}\label{lem:sound}
If $L$ intersects $\Kstar$, then $\M$ reaches a halting configuration
from $\eta$.
\end{lemma}
\begin{proof}
A word of the intersection is balanced by Lemma~\ref{lem:balance}, and
we write it as $\sig\gam$ as above. After the loading segment, the word
is at position $p_0$ and the work counts of $b_1$ and $b_2$ are $d_1$
and $d_2$. We claim that, as long as the word reads instructions, its
position and the work counts of the two current atoms form the
configuration that $\M$ reaches from $\eta$ after the same number of
steps.

The first row of~\eqref{eq:instructions} preserves this property. By
Lemma~\ref{lem:branch}, the other two rows are taken exactly when the
corresponding branch of the decrement applies, and by
Lemma~\ref{lem:draw} the atom taken in the third row has work count zero
and the two current atoms are different, so that the other counter is
not affected. Since $\gam\in\LM$, a halting position is reached, and so
$\M$ halts from $\eta$.
\end{proof}

\begin{lemma}\label{lem:complete}
If $\M$ reaches a halting configuration from $\eta$, then $L$ intersects
$\Kstar$.
\end{lemma}
\begin{proof}
Let $k$ be the number of zero branches in the halting computation.
Choose an even number $n\ge k+2$ and pairwise distinct atoms
$a_1,\ldots,a_n$, and let $\sig$ be the word of
Lemma~\ref{lem:realize}. By Proposition~\ref{prop:supply}, after $\sig$
the bin $\Bz$ contains one token for each of these atoms, while $\Bo$
and $C$ are empty. Let $\gam$ consist of the loading segment with
$b_1=a_1$ and $b_2=a_2$, of the letters that~\eqref{eq:instructions}
prescribes for the steps of the halting computation, where the $i$-th
zero branch draws the atom $a_{i+2}$, and of a cleanup that removes all
remaining tokens.

By induction on the number of steps, the work counts of $b_1$ and $b_2$
are the values of the counters, so that every decrement of a positive
counter finds a token to remove and every zero branch abandons an atom
whose work count is zero. The only tokens that remain at the halting
position are unused atoms in the reserve and tokens of $b_1$ and $b_2$
in the work bin, and so $\sig\gam$ is balanced and belongs to $L$.
\end{proof}

Theorem~\ref{thm:shuffle} is now immediate. The automaton of
Lemma~\ref{lem:automaton} is computed from $\M$ and $\eta$, and by
Lemmas~\ref{lem:sound} and~\ref{lem:complete} its language intersects
$\Kstar$ exactly when $\M$ halts from $\eta$, which is undecidable.

\section*{AI Disclosure}

The idea of studying the intersection of a quasi-regular language with
the iterated shuffle of matched pairs, as a route to reachability in
data VASS, is due to the author. The proof of undecidability was
produced by two large language models, ChatGPT 6.2 Astra and Claude
Fable 5.2 High, which were asked to determine whether the intersection
problem is decidable or undecidable and which recorded their attempts in
a series of Markdown working files. The text was also edited with the
help of Claude Fable 5.2, and the author takes full responsibility for
its content.

\bibliography{references}

\end{document}